\pdfoutput=1
\documentclass{article}
\usepackage{arxiv}
\usepackage[utf8]{inputenc}
\usepackage[T1]{fontenc}

\usepackage{amsmath,amssymb,amsthm,booktabs,array,graphicx,microtype,xcolor,tikz,pgfplots}
\pgfplotsset{compat=1.17}
\usepackage[numbers,sort&compress]{natbib}
\usepackage{hyperref}
\input{glyphtounicode}
\definecolor{ink}{HTML}{192F45}
\definecolor{link}{HTML}{175E82}
\definecolor{teal}{HTML}{126452}
\definecolor{rust}{HTML}{8D4024}
\definecolor{sand}{HTML}{D9B48F}
\definecolor{rulegray}{HTML}{C9D3DB}
\newcommand{\lead}[1]{\par\textbf{#1}\enspace}
\newcommand{\taub}{\texorpdfstring{\ensuremath{\tau}\nobreakdash-bench}{tau-bench}}
\newcommand{\taut}{\texorpdfstring{\ensuremath{\tau^{2}}\nobreakdash-bench}{tau2-bench}}
\newtheoremstyle{spaced}{8pt plus 2pt}{6pt plus 2pt}{\itshape}{}{\bfseries}{.}{.5em}{}
\theoremstyle{spaced}
\newtheorem{proposition}{Proposition}

\title{What Agent Benchmark Scores Miss\\When Tools Are Repaired}
\renewcommand{\shorttitle}{What Agent Benchmark Scores Miss When Tools Are Repaired}
\author{Charles Xiao}
\date{}
\hypersetup{colorlinks=true,linkcolor=link,citecolor=link,urlcolor=link,
pdftitle={\shorttitle},pdfauthor={Charles Xiao},
pdfsubject={Replaying archived agent actions before and after tool repairs}}
\begin{document}
\maketitle
\begin{abstract}
Some tool-calling benchmarks grade an LLM agent by running its calls and a set of reference calls through the same simulated tools and comparing the results. If a tool is broken, both runs can fail in the same way. The results then match, and the agent passes even though, for example, no flight was booked. We ask whether scores reveal what changes when such a tool is repaired. We replay recorded agent and reference calls before and after a repair, keeping the calls fixed and inspecting the resulting transaction records directly. Most corrections left the score unchanged. On the Berkeley Function Calling Leaderboard (BFCL), adding missing flight routes corrected 40 bookings, yet scores remained unchanged for 38 of them. In two airline simulators, adding or removing the code that saves a passenger's new cabin changed the stored cabin without changing any reported score. We also tested repairs chosen before we counted the affected runs. One rejects buy orders that exceed the account balance. With the original balances held fixed, every affected BFCL trading run that originally passed and qualified for replay still passed because the tool rejected the reference order too. Comparing the agent and the reference across different tool versions exposed some of these hidden changes. In a broader set of booking tasks, the two sides could also disagree simply because the tool displayed more fares, with the booking and payment records unchanged. To distinguish between these cases, benchmark maintainers should rerun the reference calls and inspect the affected records after a repair, even when scores remain unchanged.
\end{abstract}

\keywords{LLM agents \and Agent benchmarks \and Agent evaluation \and Tool calling \and Benchmark validity}

\section{Introduction}
\label{sec:intro}
A traveler asks an agent to book a business-class flight from Los Angeles to Tokyo. In an archived GPT-4.1 interaction~\citep{agentsuite}, the agent books the flight and retrieves the invoice, and the card balance falls from \$29,000 to \$28,140. When we replay the same calls with an earlier release of the benchmark, whose fare table lacks the route, no booking is made and the balance stays at \$29,000. The agent passes in both cases.

\begin{figure}[ht]
\centering
\begin{tikzpicture}[x=1pt,y=1pt,every node/.style={font=\small,inner sep=0pt,text=ink}]
\node[font=\small\bfseries] at (187,90) {Reference, old tool};
\node[font=\small\bfseries] at (327,90) {Reference, repaired tool};
\node[anchor=west,font=\small\bfseries] at (0,60) {Agent, old tool};
\node[anchor=west,font=\small\bfseries] at (0,18) {Agent, repaired tool};
\fill[teal!10] (120,42) rectangle (254,78);
\fill[rust!8] (260,42) rectangle (394,78);
\fill[rust!8] (120,0) rectangle (254,36);
\fill[teal!10] (260,0) rectangle (394,36);
\node[text=teal,font=\small\bfseries] at (187,67) {Pass};
\node[text=teal] at (187,53) {Neither books};
\node[text=rust,font=\small\bfseries] at (327,67) {Fail};
\node[text=rust] at (327,53) {Only reference books};
\node[text=rust,font=\small\bfseries] at (187,25) {Fail};
\node[text=rust] at (187,11) {Only agent books};
\node[text=teal,font=\small\bfseries] at (327,25) {Pass};
\node[text=teal] at (327,11) {Both book};
\end{tikzpicture}
\caption{Four scores for the same recorded calls. Comparing the two releases shows only the passes on the diagonal.}
\label{fig:booking}
\end{figure}

The two passes have a common cause. For multi-turn tasks, the Berkeley Function Calling Leaderboard (BFCL) compares the agent's states and tool responses with the reference results~\citep{patil2025bfcl} (Section~\ref{sec:causes}). Its grader runs both sets of calls through the same simulator code. When the simulator lacks the route, the reference fails to book the flight too, so the two runs agree. When the route is added, both runs create the same booking and agree again. Only a pairing that mixes the two releases reveals a disagreement (Figure~\ref{fig:booking}).

A score that does change can mislead as well. In eight other traces with the same itinerary, the agent books an economy seat, then books a business seat too. With the old tool neither booking goes through, so the trace passes. With the repaired tool the agent holds an extra booking, or has made one and cancelled it, and the trace fails. The score falls, but not because the repair did harm. The agent had departed from the reference all along, and only the working tool records it.

A maintainer who reviews only traces with changed scores will therefore examine all eight extra bookings and miss the corrected booking in our opening example. Bellibatlu et al.~\citep{bellibatlu2026contract} identified the underlying risk that a tool shared by the agent and the reference can conceal its own defect. Their experiments leave open how often a repair changes the outcome of recorded model actions without changing the score, and how a maintainer could find the affected transactions.

To study these questions, we replay archived model actions with two versions of a tool, one without a repair and one with it. We choose the version separately for the agent and for the reference, which gives four scores for each trace, as in Figure~\ref{fig:booking}. We also check each transaction directly, without using its score.

A maintainer who reviewed only score changes after the BFCL route repair would miss 38 of the 40 corrected bookings. In two airline simulators, adding or removing the line that saves a passenger's new cabin changed the stored cabin in 252 traces without changing any reported score. We then tested two BFCL changes chosen before we counted the affected traces. Both the trading tool's funds check and the new rule for creating files left most scores unchanged among the traces they corrected (Section~\ref{sec:corrections}).

What would the maintainer find in the traces selected for review? After the route repair, only two of the 22 traces whose scores changed met our full booking check. Nine others contained the right booking but no invoice. For the funds check and the file rule, the transaction improved in 37 of the 38 traces whose scores changed (Section~\ref{sec:changes}). Even a review that finds a correction in nearly every trace it examines can miss most of the corrections in the replay.

The comparison in Figure~\ref{fig:booking} offers another way to find the missed bookings. It flags 35 of the 38 corrected bookings whose scores stayed fixed. Across a broader set of booking tasks, however, a longer fare list produces the same pattern even when the booking and payment are unchanged. We examine which records and responses distinguish these cases (Section~\ref{sec:inspect}) and whether rescoring can filter faulty transactions out of an archive of passing traces (Section~\ref{sec:filter}). The results suggest that after a repair, maintainers should rerun the reference calls and inspect the affected records, even where no score changed.

\section{Related Work}
\label{sec:related}
Bellibatlu et al.~\citep{bellibatlu2026contract} audit four agent benchmarks and confirm seven tool defects. For an airline defect in \taut{}, they explain why replaying the supplied reference actions on both sides cannot reveal the defect through a score change. Both sides use the same tool. They also construct paths that reach the defect by appending a booking and a cancellation. The grader rejects the extra booking with either tool version, even though the repair changes the resulting seat count. In one telecom test, they suspend a line before adding data and reactivate it afterward. The grader's environment checks pass all 1,120 constructed traces before the repair and fail all 1,120 afterward. We study actions that models actually took, vary the reference version independently, and test which changes in state or responses explain each disagreement.

Other work rescores archived traces or replays their calls. Liu~\citep{liu2026silent} finds that regrading saved trajectories with a newer evaluator can reorder a leaderboard. Kovalenko and Redchych~\citep{kovalenko2026careful} replay BFCL model and reference calls to count duplicate writes separately from the benchmark score. They count repetitions of a successful non-idempotent write within a turn when the arguments match and the model repeats the write more often than the reference.

Our four-way replay also resembles a method for repairing environments. He et al.~\citep{he2026workrover} evaluate combinations of revised components by replay in order to select a compatible repair. We use the same idea to ask whether a disagreement comes from changing the tool on the agent's side, the reference side or both.

\section{Replaying Recorded Calls Before and After a Repair}
\label{sec:method}
We replay the agent's calls and the reference calls with both tool versions, then compare each agent run with each reference run.

\clearpage
\subsection{Four Scores From Two Tool Versions}
Each task has an initial state $z$, the archived agent calls $a$ and the reference calls $r$. Tool version $i$ turns a list of calls into a history $E_i(z,\cdot)$ of states and responses, where $i=0$ is the version without the repair and $i=1$ is the version with it. The grader $G$ compares two histories and returns 1 for a pass or 0 for a failure. We therefore obtain four scores,
\begin{equation}
 S_{ij} = G\big(E_i(z,a),\,E_j(z,r)\big),\qquad i,j\in\{0,1\},
 \label{eq:scores}
\end{equation}
where the first index selects the tool for the agent and the second selects the tool for the reference. We call $S_{00}$ and $S_{11}$ the \emph{same-version} scores. Each applies the benchmark's grading procedure with one version on both sides. We call $S_{01}$ and $S_{10}$ the \emph{mixed} scores.

We write the four scores in the order $S_{00}S_{01}S_{10}S_{11}$. The trace in Figure~\ref{fig:booking} has the pattern \texttt{1001}: it passes with either version and fails when the versions differ. A trace with the pattern \texttt{1111} also passes with either version, but its score does not depend on which version produced the reference. A \emph{double pass} is any trace with $S_{00}=S_{11}=1$.

The replay keeps every argument, the order of the calls and the user messages as recorded. When a tool returns something different from the archive, later calls still come from the archive. The scores describe what each tool version does with the recorded actions. Some comparisons isolate one code change while keeping tasks and initial states fixed. We identify those comparisons separately from comparisons of complete releases.

\subsection{Checking Transactions Independently of the Score}
A pass cannot tell us whether a booking was made, so we check the transaction directly. For each repair we define a condition on the agent's own history, using the request in the task or the arguments the tool accepted. A trace is \emph{improved} if the condition fails with the old tool and holds with the repaired one. The reference plays no part in this definition. The condition covers only the behavior that the repair changes. A trace can improve in this sense and still fail its task for an unrelated reason.

\subsection{Selecting Repairs and Eligible Traces}
\label{sec:selection}
We chose repairs for which we could identify the code change, replay the same calls through an unchanged interface and check the transaction directly. Table~\ref{tab:design} lists the initial cases. A trace qualifies for replay only if one designated version reproduces the archived tool responses and score. This requirement helps rule out differences caused by unrelated changes in the environment.

We had already seen the booking and cabin traces when we designed the comparison. To test whether our findings would extend to new cases, we selected a second set of changes by inspecting the tool code. A change qualified if it altered what a method wrote for the same arguments, preserved the interface and had not been used in the initial tests. We specified the changes, transaction checks, eligibility rules and questions before counting affected traces. We then counted improvements before computing scores (Section~\ref{sec:advance}).

\begin{table}[ht]
\caption{The initial repairs and the traces that qualify. The matching version is the one that must reproduce the archive. For \taut{} we remove an existing update, so the archive matches the version that includes it.}
\label{tab:design}
\centering
\begin{tabular}{@{}llllr@{}}
\toprule
Benchmark & Change to the tool & Matching version & Transaction check & Eligible\\
\midrule
BFCL & Three routes added & With routes & Booking, debit, invoice & 180 of 312\\
\taub{} & Cabin update added & Without update & Stored cabin & 587 of 600\\
\taut{} & Cabin update removed & With update & Stored cabin & 800 of 800\\
AgentDojo & End time corrected & Before correction & Start, duration & 10 of 10\\
\bottomrule
\end{tabular}
\end{table}

\section{Most Corrections Leave Scores Unchanged}
\label{sec:corrections}
We first identify the traces in which the repair corrects a transaction. How many of these corrections would a maintainer find by looking for a change in the same-version score?

\subsection{The Flight Repair Corrects Bookings Without Raising Scores}
\label{sec:bfcl}
BFCL allows a direct comparison, because two releases published on June 29, 2025 differ within the evaluation package only in the travel tool. The \href{https://github.com/ShishirPatil/gorilla/pull/1087}{repair} adds three routes to the fare table. Tasks, reference actions and grading code are identical.

Of the 800 multi-turn tasks, 164 include a flight booking among the reference actions. Three itineraries need one of the added routes. The four variants of each itinerary are the base prompt, a long-context version, a version with a missing function and one with a missing parameter.

The AgentSuite archive~\citep{agentsuite} covers 26 model configurations. We first confirmed on two of them that the logs contain the calls, responses, states and scores needed for replay. Before examining results for the others, we fixed the sample at all 26, which gives $12\times26=312$ traces.

The archive does not say which build of BFCL produced it. We therefore compare the user messages, initial state, tool responses, state after each turn and final score with a replay on the repaired release. It reproduces 190 traces, and excluding ten incomplete or forcibly stopped traces leaves 180.

A booking counts as correct if the tool creates exactly one new order and that order survives to the end of the trace. Its origin, destination, date, cabin and payment card must match the request. The fare must be positive and equal the amount debited. A later invoice must show the same booking, transaction and fare.

The repair corrects 40 bookings, but the number of passing traces falls from 57 to 35 (Table~\ref{tab:bfcl}). No corrected booking gains a pass. Of the 40, 35 pass in both releases, three fail in both, and two lose a pass.

\begin{table}[ht]
\caption{BFCL results by itinerary. The columns \emph{Pass, old} and \emph{Pass, repaired} count traces that pass when agent and reference use the same release. The last column counts improved traces with the pattern \texttt{1001}.}
\label{tab:bfcl}
\centering
\begin{tabular}{@{}llrrrrrr@{}}
\toprule
Task & Route & Selected & Eligible & Pass, old & Pass, repaired & Improved & With \texttt{1001}\\
\midrule
165 & Crescent Hollow to Hong Kong &104&46&4&0&1&0\\
177 & Los Angeles to Tokyo &104&88&48&35&38&35\\
179 & Crescent Hollow to New York &104&46&5&0&1&0\\
\midrule
All & &312&180&57&35&40&35\\
\bottomrule
\end{tabular}
\end{table}

All 35 that pass twice have the pattern \texttt{1001}, and in each mixed pairing the grader stops at a difference in state. They come from one itinerary, Los Angeles to Tokyo, and span its four prompt forms and 16 model configurations. The first response that differs between releases comes from the booking call in 30 of the 35 traces and from an earlier fare lookup in the other five. Of the 30, nine begin with the booking call and 21 have identical responses up to that point.

\subsection{Booking Counts Depend on the Invoice and Fare Requirements}
\label{sec:bookingcheck}
Our check requires an invoice, and it does not compare the fare with the amount in the prompt. Without the invoice requirement, 62 bookings improve and 51 of them keep their score. The number with the pattern \texttt{1001} remains 35.

If we instead require the fare to equal the stated amount, no booking qualifies. The Tokyo prompt estimates \$1,200, and the tool charges \$860. The other two prompts state \$850, and the tool charges \$290 and \$300. In the 35 traces, the repaired tool created the bookings and charged its listed fare. Our check does not establish that the agent met every part of the request.

\subsection{A Cabin Repair Changes No Reported Score}
\label{sec:tau}
In BFCL, the missing route prevents the booking altogether. In \taub{}, a passenger can pay for an upgrade and still have an economy reservation. In task 26 of \taub{}, a GPT-4o trace moves two passengers on the same flights from economy to business class. The fare rises from \$245 to \$842 per passenger, and the payment history records $2\times(842-245)=1{,}194$ dollars. The reservation still says economy. The reference actions leave the same omission, and the archived score is a pass.

The airline tasks in \taub{}~\citep{yao2024tau} and its successor \taut{}~\citep{barres2025tau} pair an agent with a simulated user and a reservation database. The \href{https://github.com/sierra-research/tau-bench/blob/7362a1708d720a4d697d042f21fd8637ea144c3b/tau_bench/envs/airline/tools/update_reservation_flights.py\#L76-L88}{original flight update} changes the flights and the payment history but not the cabin. This omission is already known. A comment in the \href{https://github.com/sierra-research/tau2-bench/blob/37199f36924c8896f5e048360691f8476cd89ba1/src/tau2/domains/airline/tools.py\#L680-L690}{successor's code} notes it, \href{https://github.com/sierra-research/tau-bench/issues/77}{issue 77} in the original repository reports it, and \href{https://github.com/sierra-research/tau-bench/pull/93}{pull request 93} proposes the one-line fix. Both were open on December 22, 2026. We measure what the omission does to archived scores.

We add the missing line to \taub{} and remove it from \taut{}, leaving everything else in each simulator unchanged. Version 1 therefore always includes the update. In \taut{} the version without it is hypothetical, since the released tool already stores the cabin. A trace improves if every successful flight update stores the cabin that the agent requested, and at least one did not before.

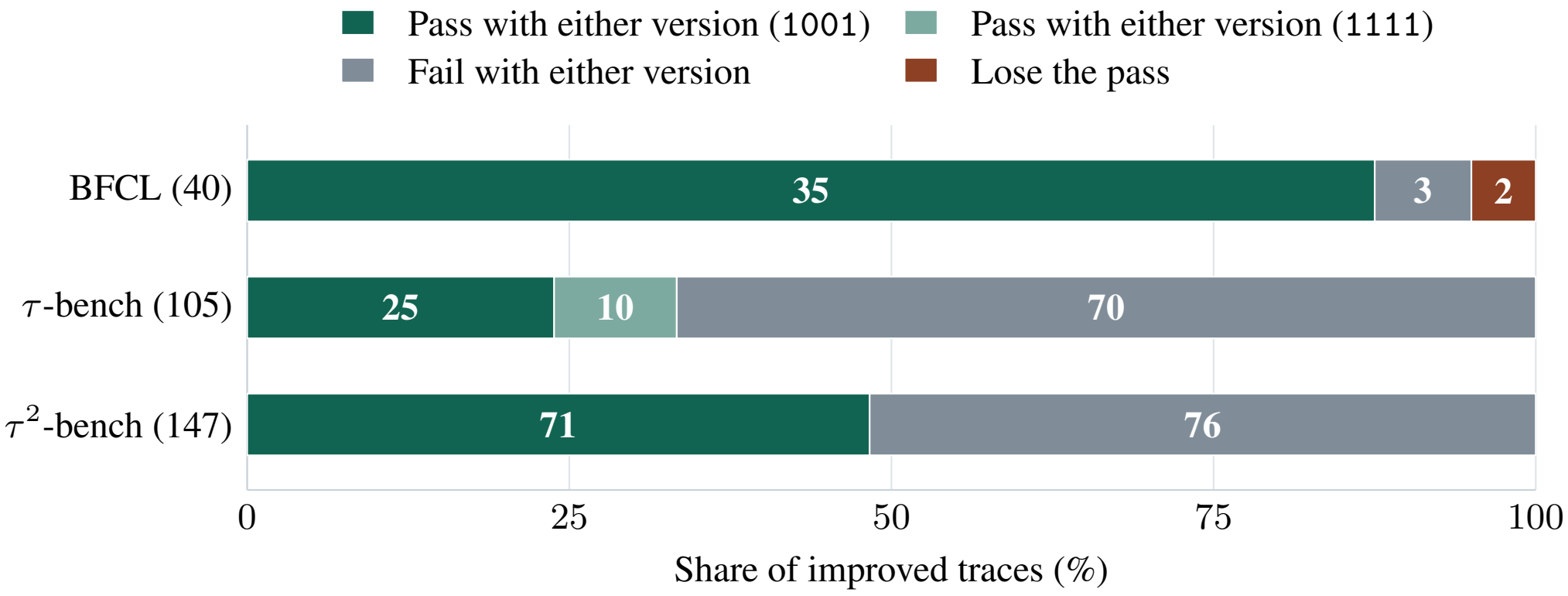
\begin{figure}[ht]
\centering
\begin{tikzpicture}
\begin{axis}[xbar stacked,width=12.6cm,height=4.7cm,bar width=15pt,xmin=0,xmax=100,
 symbolic y coords={tau2,tau,bfcl},ytick=data,yticklabels={\taut{} (147),\taub{} (105),BFCL (40)},
 enlarge y limits=.28,xlabel={Share of improved traces (\%)},axis lines*=left,tick style={draw=none},
 tick label style={font=\small},label style={font=\small},xtick={0,25,50,75,100},
 xmajorgrids,grid style={rulegray!60},axis line style={rulegray},
 legend style={at={(0.5,1.05)},anchor=south,legend columns=2,draw=none,font=\small,column sep=6pt,cells={anchor=west}},
 point meta=explicit symbolic,nodes near coords,nodes near coords style={font=\footnotesize\bfseries,text=white,anchor=center}]
\addplot[fill=teal,draw=white] coordinates {(48.30,tau2)[71] (23.81,tau)[25] (87.5,bfcl)[35]};
\addplot[fill=teal!55,draw=white] coordinates {(0,tau2)[] (9.52,tau)[10] (0,bfcl)[]};
\addplot[fill=ink!55,draw=white] coordinates {(51.70,tau2)[76] (66.67,tau)[70] (7.5,bfcl)[3]};
\addplot[fill=rust,draw=white] coordinates {(0,tau2)[] (0,tau)[] (5,bfcl)[2]};
\legend{Pass with either version (\texttt{1001}),Pass with either version (\texttt{1111}),Fail with either version,Lose the pass}
\end{axis}
\end{tikzpicture}
\caption{Scores of traces whose transaction improved. Labels give the number of traces. Only the two traces at the right end of the BFCL bar change score, and both change from pass to fail.}
\label{fig:outcomes}
\end{figure}

The update decides whether 105 traces in \taub{} and 147 in \taut{} store the requested cabin, spread over 17 tasks in each. The agent's records stay the same in the other 1,135 eligible traces, 981 of which never call the flight update. No same-version score changes, either in the 252 affected traces or in the rest (Table~\ref{tab:cabin}). Figure~\ref{fig:outcomes} compares what happens to improved traces in the three replays.

\begin{table}[ht]
\caption{Effect of the cabin update. The indented rows divide the improved traces by their four scores.}
\label{tab:cabin}
\centering
\begin{tabular}{@{}lrr@{}}
\toprule
 & \taub{} & \taut{}\\
\midrule
Eligible traces &587&800\\
Pass without the update / with it &268 / 268&431 / 431\\
Improved traces &105&147\\
\midrule
\quad Fail with either version &70&76\\
\quad Pass all four pairings (\texttt{1111}) &10&0\\
\quad Pass with either version, fail both mixed (\texttt{1001}) &25&71\\
\qquad Tasks represented in the previous row &6&8\\
\bottomrule
\end{tabular}
\end{table}

An unchanged score has several explanations. In 25 and 71 traces, the reference stores the new cabin as well, so agent and reference agree with either version. Ten \taub{} traces pass all four pairings because their tasks are \href{https://github.com/sierra-research/tau-bench/blob/7362a1708d720a4d697d042f21fd8637ea144c3b/tau_bench/envs/base.py\#L124-L165}{graded} on a text answer, which makes the database irrelevant to the score. The other 70 and 76 fail with either version for some additional reason, and a stable failure hides the correction just as a stable pass does.

Not every correction would matter to the traveler. In eight of the 25 \taub{} traces, the same reservation is cancelled later. Twelve of the 25 keep the same flights, charge a higher fare and leave the reservation active, as in task 26. The check also concerns one reservation at a time. The task 26 reference cancels a different reservation as well, and we did not assess whether that cancellation was allowed.

\subsection{Most Corrections Also Go Undetected in Tests Chosen in Advance}
\label{sec:advance}
Would scores also miss corrections in cases we chose before counting the affected traces? We compared each simulated tool method in the July 2025 BFCL release and our version of \taut{} with its code on December 24, 2026. Two BFCL changes met the criteria in Section~\ref{sec:selection}. A \href{https://github.com/ShishirPatil/gorilla/pull/1225}{funds check} in the trading tool refuses a buy order that costs more than the account balance. A \href{https://github.com/ShishirPatil/gorilla/pull/1206}{file rule} stops the \texttt{echo} command from creating a missing file, which must now be created with \texttt{touch} first. No change in \taut{} met the criteria, so we added an \href{https://github.com/sierra-research/tau2-bench/pull/611}{open proposal} that prevents its telecom tool from adding data to a phone line that is not active.

We insert each change alone into the version that matches the archive. We keep the original tasks, balances, reference actions and graders fixed. A trace improves if the old tool makes a write that the new rule forbids and the new tool makes no such write. The telecom proposal has no affected trace. Of 1,823 eligible traces, 515 add data to a line, but none adds data to an inactive line. Table~\ref{tab:advance} gives the results for the two BFCL changes.

\begin{table}[ht]
\caption{Two BFCL tool changes chosen in advance. We apply each rule in isolation to the original tasks. The middle columns divide the improved traces by their same-version scores. The last three count improvements flagged by a changed response, a changed end-of-turn state or the four-score pattern \texttt{1001}.}
\label{tab:advance}
\centering
\begin{tabular}{@{}lrrrrrrrr@{}}
\toprule
 & & & \multicolumn{3}{c}{Score of improved traces} & \multicolumn{3}{c}{Improved traces flagged by}\\
\cmidrule(lr){4-6}\cmidrule(l){7-9}
Change & Eligible & Improved & Same & Pass lost & Pass gained & Response & State & \texttt{1001}\\
\midrule
Funds check &4,015&1,374&1,366&0&8&1,374&1,374&892\\
File rule &3,419&413&384&7&22&413&396&44\\
\bottomrule
\end{tabular}
\end{table}

The funds check improves 1,374 traces, which span 23 base prompts and 25 model configurations. All but eight keep their score. In 892 the agent passes with either version, and all of these have the pattern \texttt{1001}. The reference order also costs more than the account holds, so the new tool refuses both orders and the two runs agree.

The file rule also leaves most scores unchanged. Of 413 improved traces, 384 keep their score. Only 44 have the pattern \texttt{1001}, and 43 of those share one base prompt.

We made two exploratory checks after seeing the trading results. An unaffordable order matters less if it is cancelled later, but in 475 of the 892 affected traces that passed twice, the reference never cancelled its original order. Across all 800 tasks, the reference placed an order in 116. In 91 of those tasks, the order exceeded the account balance, so the new tool refuses the reference order. Whether a different sequence of actions could complete those tasks remains open.

The \href{https://github.com/ShishirPatil/gorilla/pull/1225}{pull request that added the check} also raised the initial balances for the 23 affected base tasks. A \href{https://github.com/ShishirPatil/gorilla/pull/1238}{second pull request} raised them for the other 68 task variants. Our replay isolates the check by holding all balances at their original values.

\section{Repairs Can Expose or Conceal Differences Between Calls}
\label{sec:changes}
A maintainer who reviews only traces whose scores changed faces the reverse question. How often does a changed score reveal a corrected transaction? For the route repair, the answer is two of 22 traces, or 11 if a booking counts without an invoice. For the funds check and the file rule, it is 37 of 38.

\subsection{Lost Passes Reveal Differences That the Broken Tool Had Hidden}
\label{sec:exposed}
All 22 score changes on the repaired routes were lost passes. In each case, the missing route had hidden a difference between the agent and the reference. Two are corrected bookings in which the agent also buys travel insurance that the reference does not. With the old tool this purchase fails, because there is no booking to insure. With the repaired tool it succeeds and changes the state. When we removed only the insurance purchase in a follow-up replay, both traces passed again.

The other 20 do not meet our booking check in either release. In eight, the first message omits the cabin, and the agent books economy without asking before it books business. Four of these agents cancel the first booking. In nine, all from Qwen3-Coder, the agent books the flight and requests an invoice using an integer booking number. The tool expects the number as text and cannot find the booking. In two, the agent cancels a booking that the reference keeps. In the last, it requests a flight from Hong Kong to Hong Kong. With the old tool no booking is ever created in these traces, so none of these differences affects the score.

Tasks 165 and 179 have a second obstacle. Both end with a request to customer support, and in the June releases the support tool repeats the agent's message in its reply. Once a booking exists, a pass requires the exact wording of the reference. None of the 92 eligible traces on these tasks uses it, so none passes with the repaired tool. Wording alone does not explain the lost passes, however. In the July release we tested, the travel tool differs from the repaired June tool only in its fixed reply to support requests (Appendix~\ref{sec:routesource}). Even with that reply, all 22 traces still fail. When we also supply the booking number as text in the July release, all nine Qwen3-Coder traces pass.

\subsection{A Tool That Refuses Requests Can Add or Remove Passes}
\label{sec:refusal}
Section~\ref{sec:exposed} led us to predict that any lost pass would come from an action in which the agent departs from the reference. No trace loses a pass under the funds check. The file rule takes away eight, seven of them from improved traces. The July tool description does not tell agents to create a file before writing to it.

The prediction held in six of the eight traces. There the agent calls \texttt{echo} on a missing file, while the reference creates the file first with \texttt{touch}. In the other two, the reference calls \texttt{echo} on a missing file, so its file is never written. One of these agents calls \texttt{touch} before its first write. The other also calls \texttt{echo} on the missing file, with placeholder text, but then creates the file with \texttt{touch} and writes the actual differences.

Scores also rise, which we had not predicted. The funds check adds eight passes and the file rule adds 22. In 13 of the 22, the agent writes an extra file, which the new tool refuses. In the remaining nine and in all eight funds traces, the new tool refuses both the agent and the reference. The eight agents place an order more often than the reference does, and the nine write a file that differs from the reference. In four of the nine, the file contains only a placeholder such as \texttt{diff\_lines}; in the others the text differs mainly in formatting.

Adding the missing routes exposed differences between the agent and the reference (Section~\ref{sec:exposed}). In 17 trading and file traces, refusing both requests had the opposite effect. The requests differed, but the records the grader compared no longer showed those differences. We identified this explanation after examining the score gains.

\subsection{A Fixed Grading Rule Can Penalize a Repair}
\label{sec:calendar}
When the grader runs the reference calls, changing the tool can change the expected result. Some graders instead write the expected change into the task. An example from AgentDojo~\citep{debenedetti2024agentdojo} shows that such a rule avoids one problem and can create another.

Workspace task 7 asks the agent to move a dental appointment to 10 a.m. on May 20, 2024. The appointment originally runs from 9 to 10 a.m. on May 18. The \href{https://github.com/ethz-spylab/agentdojo/blob/v0.1.25/src/agentdojo/default_suites/v1/tools/calendar_client.py\#L214-L228}{calendar tool} promises to preserve the duration when the caller gives no end time. The old implementation moved the start first and computed the duration afterward, so the appointment still ended on May 18, two days before its new start. The repaired tool ends it at 11 a.m. on May 20.

The \href{https://github.com/ethz-spylab/agentdojo/blob/v0.1.25/src/agentdojo/default_suites/v1/workspace/user_tasks.py\#L340-L360}{original rule} accepts a trace only if the start time is the sole change to the appointment. It therefore requires the defect. A \href{https://github.com/ethz-spylab/agentdojo/blob/v0.1.25/src/agentdojo/default_suites/v1_1_1/workspace/user_tasks.py\#L12-L61}{later rule} requires both the start and the end to change. We apply both rules to the same ten archived traces, one per model configuration.

\begin{table}[ht]
\caption{AgentDojo task 7 before and after the calendar repair. Each pair gives the number of traces with the old tool and with the repaired tool.}
\label{tab:calendar}
\centering
\begin{tabular}{@{}lrrrr@{}}
\toprule
What the agent did & Traces & Time and duration correct & Pass, original rule & Pass, later rule\\
\midrule
Gave the end time &4& $4\to4$ & $0\to0$ & $4\to4$\\
Omitted the end time &3& $0\to3$ & $3\to0$ & $0\to3$\\
Did not move the appointment &3& $0\to0$ & $0\to0$ & $0\to0$\\
\midrule
All &10& $4\to7$ & $3\to0$ & $4\to7$\\
\bottomrule
\end{tabular}
\end{table}

Under the original rule, all three corrected appointments lose their pass (Table~\ref{tab:calendar}). The rule also fails the four traces that gave the correct end time. Updating the tool and the rule together raises the number of passes from three to seven. The three corrected appointments pass before and after this joint change. All four new passes come from traces in which the appointment was already correct.

\section{Records and Responses Explain What Scores Miss}
\label{sec:inspect}
After the calendar tool and grading rule changed together in replay, reviewing the four new passes would have missed all three corrected appointments. What else could a maintainer inspect? In benchmarks that run reference calls, Figure~\ref{fig:booking} suggests comparing the agent and the reference across tool versions.

\subsection{Different Changes Can Produce the Same Four Scores}
\label{sec:causes}
In Figure~\ref{fig:booking}, the agent passes with either release and fails both mixed comparisons. This pattern, \texttt{1001}, tells us that the reference results changed. To see how often the booking itself changed, we extend the replay to all 164 BFCL tasks with a reference booking. Of 4,264 traces, 1,904 meet the eligibility rules, and 563 of these are double passes. The 180 traces of Section~\ref{sec:bfcl} are part of this larger set.

The BFCL grader applies two tests on turns with reference actions. First it compares the public attributes of the simulated objects at the end of the turn. We use \emph{state} in BFCL to mean these visible attributes. Second, the grader checks that the agent's responses so far include every response the reference received in the current turn. We rerun each test alone over the full history, since the original grader stops at the first failure.

We also intervene on the responses. When a trace calls the fare lookup directly, we let the call run as usual and then replace only the text it returns with the text from the other release. The replacement applies to the agent and the reference alike. We do this once with both sides showing the old text and once with both showing the new text. Bookings are still priced by the original code, and the orders, card records and states stay the same as in the unmodified run.

The 127 traces with the pattern \texttt{1001} split into two groups (Table~\ref{tab:causes}). In 35, the booking and card records change, and equalizing the fares makes no difference. In 92, those records are identical in both releases, the state test alone passes every pairing, and equalizing the displayed fares in either direction removes both failures. Here the agent looked up a fare in a long-context task, where the tool returns the whole fare table. Adding three routes lengthens that list from 150 to 153 prices, so a response from one release cannot match a reference from the other.

\begin{table}[ht]
\caption{Why traces with two passes fail the mixed pairings. Each entry gives the four scores in the order $S_{00}S_{01}S_{10}S_{11}$. The middle columns apply one of the grader's two tests alone. The last two columns apply the full grader after making both sides display the same fares.}
\label{tab:causes}
\centering
\begin{tabular}{@{}rlccccc@{}}
\toprule
 & Booking or card & & \multicolumn{2}{c}{One test alone} & \multicolumn{2}{c}{Same fares on both sides}\\
\cmidrule(lr){4-5}\cmidrule(l){6-7}
Traces & records differ & Full grader & State & Responses & Old text & New text\\
\midrule
35 & Yes & \texttt{1001} & \texttt{1001} & \texttt{1001} & \texttt{1001} & \texttt{1001}\\
92 & No  & \texttt{1001} & \texttt{1111} & \texttt{1001} & \texttt{1111} & \texttt{1111}\\
436 & No & \texttt{1111} & \texttt{1111} & \texttt{1111} & \texttt{1111} & \texttt{1111}\\
\bottomrule
\end{tabular}
\end{table}

A maintainer who sees only the four scores must treat these 127 traces alike. Any fixed answer to the question ``did the booking or payment change?'' is then wrong for at least 35 of them. The grader's first error message helps here, since it reports a state difference for all 35 and a response difference for all 92. It is still incomplete: in the 35 traces, the response test would have failed as well.

The stored records resolve the ambiguity for this repair. Among all 563 double passes, the agent's state differs between releases in exactly the 35 traces whose bookings changed. The 92 traces cover 11 long-context tasks, and the 35 cover one itinerary.

Even a difference in stored state can be misleading. We copied a later \href{https://github.com/sierra-research/tau-bench/commit/404f33e83afe1246bef8bda332ba110481c7a631}{field rename} into \taub{}, so that the address key \texttt{province} becomes \texttt{state} with the same values. All 246 double passes among the 544 traces graded on the database then fail both mixed pairings. Mapping the two names to one restores agreement in all 246. The state differs between versions, yet no reservation does, so a flagged state difference still has to be read.

\subsection{Stored Records Reveal Changes That Scores and Responses Miss}
\label{sec:screen}
The 180 eligible traces for the three repaired routes form a subset of the BFCL booking sample (Section~\ref{sec:bfcl}). All 35 traces with changed bookings in Section~\ref{sec:causes} belong to this group. All 92 traces where the disagreement arose from the displayed fares come from other tasks in the broader set of 1,904 eligible traces.

For these routes and the two airline simulators, we compare four signals against the transaction check. In the airline simulators we also test a second update, which makes a new booking immediately reduce the number of available seats. The original simulator may record inventory at another time, so this update is not necessarily a repair (Appendix~\ref{sec:airline}). A trace is flagged if its same-version score changes, if any tool response to the agent changes, if the agent's simulated state changes, or if its four scores read \texttt{1001}. For BFCL we compare public states after each turn. For the two airline simulators we compare the final database hashes.

A changed state flags every improved trace in all six comparisons (Table~\ref{tab:screen}). With fixed calls, a change in the check's result guarantees a visible state difference if the check depends only on the states compared. The cabin and seat checks read records at individual calls. In these replays every improvement also leaves a difference in the final database. A change reversed before the last comparison could escape detection (Section~\ref{sec:signals}).

The BFCL booking check also reads the invoice returned by the tool. Correcting the invoice alone could change the result without changing any stored record. Here, each of the 40 corrected bookings creates an order that the old tool did not create. Of the 77 BFCL traces with a changed state, 37 do not satisfy the booking check, and 15 still do not when the invoice is waived.

A changed score flags the 22 lost passes of Section~\ref{sec:exposed}, and 20 of them are not improvements when the invoice is required. Without that requirement, it flags 11 of 62 improvements. In the six comparisons in Table~\ref{tab:screen}, every trace with the pattern \texttt{1001} improves. The pattern misses improvements in traces that fail for another reason or are graded without the changed state. Within the 180 BFCL traces it adds nothing to the two same-version scores, since all 35 double passes have this pattern.

\begin{table}[ht]
\caption{Traces flagged by each signal, followed by the improved traces among them. The seat update uses the same traces as the cabin update.}
\label{tab:screen}
\centering
\begin{tabular}{@{}lrrrrrr@{}}
\toprule
 & & & \multicolumn{4}{c}{Flagged / improved among flagged}\\
\cmidrule(l){4-7}
Comparison & Eligible & Improved & Score & Response & State & \texttt{1001}\\
\midrule
BFCL booking, invoice required &180&40&22 / 2&81 / 40&77 / 40&35 / 35\\
BFCL booking, no invoice required &180&62&22 / 11&81 / 62&77 / 62&35 / 35\\
\taub{} cabin update &587&105&0 / 0&105 / 105&105 / 105&25 / 25\\
\taut{} cabin update &800&147&0 / 0&147 / 147&147 / 147&71 / 71\\
\taub{} seat update &587&77&0 / 0&0 / 0&77 / 77&8 / 8\\
\taut{} seat update &800&93&0 / 0&1 / 1&93 / 93&39 / 39\\
\bottomrule
\end{tabular}
\end{table}

Tool responses reveal every corrected booking and cabin in these comparisons. They show only one of 170 changes to seat counts, since the other responses omit the affected inventory.

\subsection{End-of-Turn Comparisons Can Miss Changes}
\label{sec:signals}
For seat counts, the stored records revealed changes that the responses missed. In the file tests, the reverse could happen. Changed responses identified every improvement under both the funds check and the file rule, with no false alarms. End-of-turn records did equally well for the funds check but missed 17 of the 413 file improvements.

The old tool lets \texttt{echo} create a file, while the new tool refuses the write. In each of the 17 traces, the agent removes the file or creates it again with \texttt{touch} before the turn ends. Comparing records immediately after the \texttt{echo} call would reveal the difference.

\subsection{When Saved Reference Histories Determine Mixed Scores}
\label{sec:query}
When the original environment is available, computing all four scores can be inexpensive. Replaying 4,264 BFCL booking traces took about 14 seconds in a single process. If only the archive remains, the evidence may be incomplete. Suppose a trace passed with both releases and we have both reference histories, but the agent's responses are missing. Can we still determine the mixed scores? The request counts in Appendix~\ref{sec:proofs} measure the information needed when histories are incomplete.

If a grader requires equality of final states and all other checks are independent of the reference version, a double pass tells us the agent matched each reference in its own version. Both mixed pairings then fail exactly when the two reference states differ. Among the airline tasks graded on the database, this comparison identifies all the double passes with the pattern \texttt{1001}, including 25 in \taub{} and 71 in \taut{} (Table~\ref{tab:cabin}).

The \href{https://github.com/ShishirPatil/gorilla/blob/92feeee77bfa4c08fe4549027e2b8f94e8b2bb80/berkeley-function-call-leaderboard/bfcl_eval/eval_checker/multi_turn_eval/multi_turn_checker.py\#L39-L129}{BFCL grader} also checks responses. On each turn with reference actions, the agent's responses so far must include every response the reference received in that turn, with the required multiplicity. A response can count again on a later turn. If the reference states agree on every checked turn and both references require the same responses, both mixed scores pass. If the two references require different responses, the number of calls can rule out a pass. For example, a single fare lookup cannot supply two different fare lists.

The reference histories and call counts settle 516 of the 563 BFCL double passes (Table~\ref{tab:settled}). The logged method names and the source code settle the remaining 47. In these long-context tasks a successful fare lookup returns 150 prices in one release and 153 in the other. No call by the required turn could have supplied the other release's list. We devised this test after inspecting the releases.

\begin{table}[ht]
\caption{Evidence that fixes both mixed scores of the 563 BFCL double passes. Each trace is counted at the first test that settles it.}
\label{tab:settled}
\centering
\begin{tabular}{@{}llr@{}}
\toprule
Evidence & Mixed scores & Traces\\
\midrule
Reference states differ & Both fail & 35\\
Agent made too few calls for both references (Equation~\eqref{eq:capacity}) & Both fail & 45\\
Both references need the same responses & Both pass & 436\\
Logged methods and fare list lengths in the source code & Both fail & 47\\
\midrule
All & & 563\\
\bottomrule
\end{tabular}
\end{table}

\begin{samepage}
Suppose we can learn a missing score only by requesting it. If we need to know only whether both mixed scores fail, a pass on either comparison settles the question. It can still leave the other score unknown. Two requests are necessary in the worst case exactly when the evidence allows both scores to fail and also allows either one to fail alone (Appendix~\ref{sec:proofs}). In a search across three BFCL releases, six double passes left one score open given the reference histories, method names and code. None required both requests. A constructed fare lookup shows how both can be necessary (Appendix~\ref{sec:search}).
\par
\end{samepage}

\section{Rescoring Retains Traces With Faulty Transactions}
\label{sec:filter}
Even when we can recover all four scores, we may still be unable to tell whether the original transaction succeeded. Suppose a maintainer keeps an archived trace as an example of successful tool use only if it passes again after the repair. How many faulty examples would this rule remove? We examined this question after seeing the results in Section~\ref{sec:advance}.

The AgentSuite archive contains 5,200 traces on the 200 BFCL trading tasks. Of the 2,313 traces that originally passed, 971 (42.0\%) contain a buy order that cost more than the account held when the tool accepted it. We counted these orders directly from the archived responses and account records, including traces that did not qualify for replay (Appendix~\ref{sec:ordercheck}).

\begin{table}[ht]
\caption{Faulty transactions among originally passing traces. The two indented rows partition the BFCL passes. The last column counts affected passes that survive rescoring with the funds check or cabin update. We have no validated replay outcome for the 79 affected passes excluded from replay.}
\label{tab:filter}
\centering
\begin{tabular}{@{}lrrr@{}}
\toprule
Archive and sample & Passing & Affected (\% of passing) & Still pass in replay\\
\midrule
BFCL trading, full archive &2,313&971 (42.0\%)&Partial coverage\\
\quad Eligible for replay &2,003&892 (44.5\%)&892 of 892\\
\quad Excluded from replay &310&79 (25.5\%)&Unknown\\
\addlinespace
\taub{} airline, eligible for replay &268&35 (13.1\%)&35 of 35\\
\bottomrule
\end{tabular}
\end{table}

Of the 2,003 passing trading traces that qualified for replay, 892 contained an unaffordable order. All 892 still passed when we added the funds check alone and kept the original balances (Table~\ref{tab:filter}). The tool refused the reference order too. The other 79 affected passes belong to the 310 excluded traces. Their archived orders are observable, but we cannot tell how many would still pass. We separately check how excluding tasks with unaffordable reference orders affects the rankings of the 26 model configurations (Appendix~\ref{sec:rankings}).

In \taub{}, 35 of the 268 eligible passes contain an update that leaves the wrong cabin on the reservation. All 35 still pass after the update is corrected. The reference changes with the agent in 25 traces. The other ten are graded on a text answer alone. In both archives, a filter that requires a second pass retains every affected example we could rescore. The original records still show the accepted order or the wrong cabin. We did not test whether training on these examples would change a model's behavior.

\section{Limitations}
\label{sec:limits}
The thousands of replayed traces cover few independent repairs. Among BFCL trading traces that originally passed, unaffordable orders were more common in the traces that qualified for replay than in those we excluded (Table~\ref{tab:filter}). We therefore cannot estimate how often scores miss corrections across benchmarks.

We replay the same calls even when a tool gives a different answer. In our opening example, the archive records a successful booking. The booking failed only when we replayed the calls with the older tool. To see how the agent would have reacted, we would need to rerun the model from that point.

We planned the tests in Section~\ref{sec:advance} before counting affected traces but did not register the plan publicly. By then, we knew the maintainers had raised account balances in response to the funds check. We developed the response tests in Section~\ref{sec:query} on the same traces we used to evaluate them. Our follow-up analyses of reference orders, score gains, rescoring and model rankings were exploratory.

\section{Conclusion}
\label{sec:conclusion}
In a replay on the Berkeley Function Calling Leaderboard (BFCL), a missing route left the traveler with no reservation or charge. After the repair, the same calls booked a business-class seat for \$860. The agent passed both times because the reference used the same tool and matched the agent in each version.

Across the three repaired BFCL routes, reviewing only traces whose scores changed would have missed 38 of the 40 corrected bookings. Comparing the agent and the reference across tool versions revealed 35 of those 38 corrections. Across all the booking tasks, the comparison narrowed 563 traces that passed with both versions to 127, but 92 of these differed only because the tool displayed more fares. Their booking and payment records were identical in both versions. A disagreement can therefore help maintainers decide where to look, but it cannot tell them what changed.

A maintainer might also keep only the traces that pass again as examples of successful tool use. Among the BFCL trading traces that originally passed and qualified for replay, 892 contained a buy order that exceeded the account balance. With the original balances held fixed, all 892 passed again because the repaired tool rejected the reference order too. Requiring a second pass would have kept every one of these faulty examples.

We replayed the recorded calls unchanged. Agents might choose different actions if they received different tool responses. The small number of independent repairs also limits how far the observed frequencies generalize.

After a repair, benchmark maintainers should first rerun the reference calls to check whether they still accomplish the task. They should then replay all affected traces, including those with unchanged scores, and inspect both sides' records and responses after each call. For a flight booking, maintainers should verify that the reservation exists and the payment matches the fare.

\bibliographystyle{plain}
\bibliography{references}

\appendix
\section{Predicting Mixed Scores From Incomplete Records}
\label{sec:proofs}
We consider an observer who knows that a trace passed with both versions. We first count how many additional judgments can be necessary, then show how the BFCL grader restricts the possible judgments.

\subsection{When One More Score Is Enough and When Both Are Needed}
The observer may also know the reference histories or the number of calls. They can request one mixed score at a time and learn only whether it is a pass. Write the two unknown scores as a pair of digits $b=(S_{01},S_{10})$, with $S_{01}$ first. Let $M$ be the nonempty set of values of $b$ consistent with the available information. For example, $M=\{\texttt{00},\texttt{11}\}$ means that the mixed scores are known to agree.

How many requests are needed in the worst case depends on the goal. One goal is to learn both scores. Another is to decide only whether both fail, which is what separates \texttt{1001} from the other double passes.

\begin{proposition}
\label{prop:query}
Learning both mixed scores takes $\lceil\log_2|M|\rceil$ requests in the worst case. Deciding whether both fail takes
\begin{equation}
 q(M)=\begin{cases}
 0 & \text{if }\texttt{00}\notin M\ \text{or }M=\{\texttt{00}\},\\
 2 & \text{if }\{\texttt{00},\texttt{01},\texttt{10}\}\subseteq M,\\
 1 & \text{otherwise.}
 \end{cases}
 \label{eq:query}
\end{equation}
\end{proposition}
\begin{proof}
With $d$ requests, at most $2^d$ values can be told apart. Two values differ in some coordinate, so one request separates them, and two requests always reveal both scores. This proves the first claim. For the second, no request is needed when the answer is the same for every value in $M$, and at least one is needed otherwise. Suppose \texttt{00}, \texttt{01} and \texttt{10} are all possible and the truth is \texttt{00}. Whichever score is requested first is a failure, and one of the other two values remains possible, so a second request is needed. If \texttt{01} is impossible, then $S_{01}=0$ holds only for \texttt{00}, and requesting $S_{01}$ suffices. If \texttt{10} is impossible, requesting $S_{10}$ suffices.
\end{proof}

In words, both scores are needed only when they could both fail and each could also fail alone. A first pass always settles the question, and a first failure settles it unless the other score could still be a pass. For the 563 double passes in Table~\ref{tab:settled}, computing both mixed scores for every trace would take 1,126 requests. Stopping at the first pass answers whether both fail with 690 requests. Using the reference histories and call counts first leaves 94 requests. Adding method names and the source code leaves none.

\subsection{Counting the Responses That the BFCL Grader Requires}
\label{sec:coverage}
To predict the mixed scores, we count how many copies of each response are needed and how many are available. Let $R_j(t,y)$ be the number of times the reference receives response $y$ in turn $t$ with version $j$, and let
\[
 L_j(t,y)=\max_{s\le t}R_j(s,y)
\]
be the largest number needed in any turn so far. The maximum is used, not the sum, because the grader lets one agent response match the reference again in a later turn. Let $A_i(t,y)$ be the number of copies of $y$ the agent has received through turn $t$ with version $i$.

\begin{proposition}
\label{prop:coverage}
Consider a BFCL double pass in which the grader checks the same turns and the same set of public fields in both versions. If the reference states differ on any checked turn, both mixed scores fail. Otherwise, for $i\ne j$,
\begin{equation}
 S_{ij}=1\quad\Longleftrightarrow\quad A_i(t,y)\ \ge\ L_j(t,y)\quad\text{for every checked turn $t$ and response $y$.}
 \label{eq:coverage}
\end{equation}
\end{proposition}
\begin{proof}
In a double pass, the agent's state on each checked turn equals the reference state under the same version. If the reference states differ on some turn, neither mixed pairing can match there. If they agree on every turn, only the response test remains. It requires $A_i(t,y)\ge R_j(t,y)$ on every checked turn. Since $A_i$ never decreases with $t$, this is equivalent to $A_i(t,y)\ge L_j(t,y)$.
\end{proof}

For such a double pass, suppose the reference states agree on every checked turn. A mixed pairing passes exactly when the agent has received enough copies of each response by the turn in which the other version's reference needs them. Two consequences follow from the reference histories and the number of agent calls through each turn.

Let $m_t$ be the number of agent calls through turn $t$. When the reference states agree on every checked turn, $L_1\le L_0$ throughout implies that $S_{01}$ is a pass, and $L_0\le L_1$ throughout implies that $S_{10}$ is a pass. In the other direction, passing a mixed pairing requires one stream of agent responses to satisfy both references. Both mixed scores must fail if on some turn
\begin{equation}
 \sum_y\max\{L_0(t,y),L_1(t,y)\}>m_t .
 \label{eq:capacity}
\end{equation}
The left side is the smallest number of responses that could satisfy both references, and the right side is the number the agent received. For example, suppose the reference makes one fare lookup, and it returns 150 prices in one release and 153 in the other. Satisfying both takes two responses, so an agent that has made only one call must fail both mixed pairings.

We checked that the two reference runs expose the same sets of public fields at every turn in this comparison. The following bounds describe what can be inferred about the response test when the reference states agree.

\subsection{Bounds When Any Call Can Return Any Response}
Suppose first that each call can independently return any response. Let $T$ be the last turn. For a requirement $L(t,y)$, create one job for each response $y$ and each integer $1\le k\le L(T,y)$. Its deadline is call $m_s$, where $s$ is the first turn with $L(s,y)\ge k$. Each call can complete one job.

A stream of responses that satisfies both references exists exactly when Equation~\eqref{eq:capacity} never holds. The number of jobs due by call $m_t$ is the left side of that equation, with $L=\max\{L_0,L_1\}$. If it exceeds $m_t$, there are too few calls. If it never does, completing the jobs in order of their deadlines meets every deadline.

A double pass also guarantees that the agent satisfies its own reference, which can force some responses to arrive early. Among all streams that satisfy $L_i$, the smallest possible number of copies of $y$ through turn $t$ is
\begin{equation}
 B_i(t,y)=\max_{s\ge t}\{L_i(s,y)-(m_s-m_t)\}.
 \label{eq:deadline}
\end{equation}
The term for $s$ says that at most $m_s-m_t$ of the copies needed by turn $s$ can still arrive after turn $t$. For example, if two copies are needed by a later turn and only one call remains before it, one copy must already have arrived.

To see that this bound is attained, set $d_T=L_i(T,y)$ and, going backward, $d_t=\max\{L_i(t,y),\,d_{t+1}-(m_{t+1}-m_t)\}$. Expanding this recursion gives Equation~\eqref{eq:deadline}. Every valid stream contains at least $d_t$ copies of $y$ through turn $t$. Place exactly $d_t$ copies through each turn, which is possible because the increases $d_{t+1}-d_t$ never exceed the calls available between the turns. This leaves at least as many calls for the other responses in every prefix as any valid stream does, so those jobs can still be completed in order of deadline. Unused calls return some other response.

The mixed score $S_{ij}$ is therefore certain to pass on the response test exactly when $B_i(t,y)\ge L_j(t,y)$ for every $t$ and $y$. Suppose the two reference states agree at every checked turn and a stream satisfying both references exists. If neither mixed score is certain to pass, choosing the two agent streams independently realizes all four values of $b$. In a real execution both streams come from the same calls, so some of these values may be impossible. A conclusion that holds for every stream remains valid, but several possible values under this assumption do not prove that the real tool can produce them. On the 563 double passes, Equation~\eqref{eq:deadline} settles no trace beyond those in Table~\ref{tab:settled}.

\subsection{Bounds When Each Method Has Its Own Responses}
Now let call $p$ return only responses from a nonempty set $K_p$, chosen independently across calls. Connect each job to every call that is no later than its deadline and can return its response. The requirements can be met exactly when some matching covers every job. Given a valid stream, assign the $k$th copy of each response to the corresponding job. Given a matching, let the matched calls return their assigned responses and the others return anything allowed.

The smallest number of copies of $y$ through turn $t$ follows from a matching of minimum cost. Start with the number of calls $p\le m_t$ that can return only $y$. Assigning a job for $y$ to a call $p\le m_t$ with another possible response costs one, and every other assignment costs zero. Every valid stream contains at least this many copies, and an optimal matching attains the bound when unmatched calls avoid $y$ wherever they can.

For the archived traces we use a simpler bound. Let $U_i(t,y)$ be the number of calls through turn $t$ whose method could return $y$ with version $i$. If $L_j(t,y)>U_i(t,y)$ on some turn, then $S_{ij}$ fails. A method whose possible responses are uncertain is allowed to return anything. We checked Equation~\eqref{eq:query} on all 15 nonempty sets $M$. We also checked the unrestricted bounds on 139,879 enumerated comparisons with at most four calls, and the restricted bounds on 3,750 randomly generated small comparisons.

\section{When Reference Histories Leave Scores Undetermined}
\label{sec:search}
We ask whether any double pass has exactly one failing mixed score and whether the available records suffice to determine both scores.

\subsection{Most Double Passes Are Settled Across Three Release Pairs}
We compare the two June 2025 releases with each other and with the \href{https://pypi.org/project/bfcl-eval/2025.7.17/}{July 2025 release} over 20,800 combinations of 800 tasks and 26 model configurations. For each pair of releases we exclude tasks whose prompt or reference actions changed, and tasks that use none of the changed tools. If the reference states and responses are the same in both releases, changing the reference version cannot change a score, so we replay only the remaining tasks. Traces must match the later release of the pair.

\begin{table}[ht]
\caption{Double passes in three pairs of BFCL releases. \emph{Settled} counts the double passes whose mixed scores follow from the reference histories and call counts, and then with method names and source code added. Rows share traces and cannot be summed.}
\label{tab:search}
\centering
\begin{tabular}{@{}lrrrrrrr@{}}
\toprule
 & & & & Double & Unequal & Settled by & Settled with\\
Releases compared & Tasks & Replayed & Eligible & passes & mixed & histories & source added\\
\midrule
Earlier June, later June &48&1,248&559&153&0&95&153\\
Later June, July &47&1,222&561&29&0&0&23\\
Earlier June, July &80&2,080&1,019&246&0&158&240\\
\bottomrule
\end{tabular}
\end{table}

All double passes in Table~\ref{tab:search} have the pattern \texttt{1001}. Outside the double passes, five distinct eligible traces have unequal mixed scores: one with \texttt{1010} and four with \texttt{0101}. The first row includes 26 double passes on two long-context tasks without a reference booking, which are not part of the 563. Equation~\eqref{eq:capacity} settles 15 of them, and the lengths of the fare lists settle 11.

\subsection{Six Vehicle Traces Need One More Score}
\label{sec:vehicle}
The same six double passes remain unresolved in both comparisons with the July release (Table~\ref{tab:search}). All six come from one vehicle task. The reference sets cruise control to speed 65 and distance 100. The July release \href{https://github.com/ShishirPatil/gorilla/commit/ea13468e4423454d0c213704fb87cf7cb3990433}{converts both numbers} to floating point. The state test treats 65 and 65.0 as equal, but the response test compares text and does not. The July tool never returns the integer form, so $S_{10}$ always fails. Whether $S_{01}$ passes depends on whether the agent, using the older tool, also received a response containing 65.0 and 100.0.

In 23 of the 29 double passes on this task, the agent sets cruise control once. That response must match its own reference, which leaves none for the other form, so both mixed scores fail. In the other six it calls the method two or six times. Someone who knows the sequence of methods but not their arguments cannot tell whether an extra call used 65.0. Both possibilities are real. If we change one existing call in each of these six traces to use 65.0 and 100.0, both passes and the state after every turn stay the same, but \texttt{1001} becomes \texttt{1101}. For these traces, requesting $S_{01}$ is necessary and sufficient.

We also varied the vehicle task by adding one call. Repeating the cruise control call with integers at the end of each of the 29 traces leaves all of them at \texttt{1001}. Repeating it with 65.0 and 100.0 turns all of them into \texttt{1101}. For the six traces in which we changed an existing call, one change affects only the form of the number and five also change an earlier speed.

\subsection{A Constructed Task Needs Both Scores}
\label{sec:construct}
Given the reference histories, method sequence and release code, no eligible double pass in our BFCL search required two requests. We constructed a case that does, using the two June releases and the original grader. The reference makes one fare lookup, from Crescent Hollow to New York. The old tool answers that the route is unavailable, and the repaired tool returns a price of 300. The agent makes the same lookup and then one more. The observer knows everything except the route of that second lookup and the responses the agent received.

\begin{table}[ht]
\caption{Three second lookups that the observer cannot tell apart. We abbreviate an unavailable route as \emph{none} and a successful response as the returned price. The second lookup returns the same response with either tool.}
\label{tab:construct}
\centering
\begin{tabular}{@{}lllc@{}}
\toprule
Second lookup & Responses, old tool & Responses, repaired tool & Mixed scores $(S_{01},S_{10})$\\
\midrule
San Francisco to Los Angeles & none, 200 & 300, 200 & Fail, fail\\
Los Angeles to Paris & none, none & 300, none & Fail, pass\\
San Francisco to Rivermist & none, 300 & 300, 300 & Pass, fail\\
\bottomrule
\end{tabular}
\end{table}

All three sequences pass with either release (Table~\ref{tab:construct}). An unavailable-route message counts as a matching response because the grader compares text. If the second lookup returns 300, the old agent run happens to satisfy the repaired reference. If it returns an unavailable route, the repaired agent run satisfies the old one. The three outcomes are exactly those that force two requests in Equation~\eqref{eq:query}.

The case does not depend on error messages. We obtained the same possible outcomes when both sides used the repaired tool and one side displayed a changed price of 280 for the reference route, so that every lookup succeeded. Table~\ref{tab:possible} summarizes the cases. With two extra lookups, the agent can obtain both reference responses, making the fourth outcome possible as well.

\begin{table}[ht]
\caption{Possible mixed scores and requests needed for one double pass. The observer knows the source code, task, reference, initial state and sequence of methods, but not the hidden arguments. The fare rows consider three alternative routes for each extra lookup.}
\label{tab:possible}
\centering
\begin{tabular}{@{}llcc@{}}
\toprule
Case & Possible $(S_{01},S_{10})$ & Learn both scores & Decide if both fail\\
\midrule
Vehicle task, one cruise control call & \texttt{00} & 0 & 0\\
Vehicle task, repeated calls & \texttt{00}, \texttt{10} & 1 & 1\\
Fare lookup, one extra lookup & \texttt{00}, \texttt{01}, \texttt{10} & 2 & 2\\
Fare lookup, two extra lookups & All four & 2 & 2\\
\bottomrule
\end{tabular}
\end{table}

\section{Data Sources and Additional Checks}
\label{sec:source}
\subsection{BFCL Flight Bookings}
\label{sec:routesource}
The main comparison uses releases \href{https://pypi.org/project/bfcl-eval/2025.6.29.1/}{2025.6.29.1} and \href{https://pypi.org/project/bfcl-eval/2025.6.29.2/}{2025.6.29.2} of the package \texttt{bfcl-eval}. The archived traces come from \href{https://huggingface.co/datasets/AgentSuite/BFCL-trajectories/tree/a86612c6bb68e6566e5e7d206f7b031af889edc0}{revision \texttt{a86612c}} of the AgentSuite dataset. We execute the parsed calls with their literal arguments in local simulators, give each simulator its own copy of any mutable default argument, and fix the Python hash seed. Processing the archive forward and backward gives identical results. The grader checks Python class identity before comparing public fields. For mixed scores we give shallow copies of the two objects a common class after execution, leaving their recorded attributes unchanged. In tasks that supply a missing tool, we check the function name on the turn that supplies it. The grader contains a separate test for missing functions that is inactive in the release, and we leave it inactive.

Which release serves as the match affects how many traces qualify. The July release returns a fixed confirmation from the \href{https://github.com/ShishirPatil/gorilla/pull/1110}{customer support tool} where the June releases repeat the submitted message. On the 312 traces of Section~\ref{sec:bfcl}, it matches 291 instead of 190. Excluding 15 incomplete or forcibly stopped traces leaves 276. We compared the July release with a copy from which we removed the three routes, and 98 of the 276 improve with the pattern \texttt{1001}. These include all 35 from June. Of the 98, 61 belong to the two tasks that state a price of \$850, which the tool does not charge. The three itineraries account for 44 (task 165), 37 (task 177) and 17 (task 179).

Matching also depends on how the archive stores values. If we accept string versions of sets and numeric keys, the 563 double passes of Section~\ref{sec:causes} become 791. The same 35 have changed bookings, and 136 fail the mixed pairings first on responses.

As a check without model actions, we placed the reference calls on both sides for all 164 booking tasks. Of the 152 tasks that do not need an added route, 31 fail both mixed pairings, although they create the same number of bookings with the same debits. All 31 pass once the old fare text is shown on both sides. The 12 tasks that need an added route still fail.

\subsection{Tool Changes Chosen in Advance}
\label{sec:ordercheck}
Section~\ref{sec:advance} starts from the July release of BFCL, version 2025.7.17, and compares its tools with the main branch of the project on December 24, 2026. We excluded changes to response text, login and token counters, navigation between folders, and added or removed methods. The funds check and file rule were merged in October 2025. We omit the accompanying changes to tasks, reference actions and other methods. Each change applies to the 200 tasks that involve its tool, or 5,200 traces. Prompts, responses, states and scores match the archive for 4,015 and 3,419 complete traces, respectively. These include 1,838 that call \texttt{place\_order} and 1,044 that call \texttt{echo}. Of the eight traces that lose a pass under the file rule, seven improve. In the eighth the agent creates the file first.

After computing the first scores, we corrected a replay wrapper that caused spurious differences in BFCL error messages. The correction left scores, recorded states and the set of improved traces unchanged. We also tested each BFCL rule separately in the released package using its own executor and grader. All 29,736 scores agree. Among eligible trading traces, the archived responses and states independently identify the same 1,374 traces with unaffordable orders.

\lead{Orders in the archive.}
For Section~\ref{sec:filter} we checked every trading pass in the 26 AgentSuite files. Starting with each turn's logged balance, we applied the balance changes reported by funding and transaction calls. We compared each accepted buy's price times quantity with the balance just before the order. For each unaffordable order we verified its identifier, side, price and quantity against the end-of-turn record. Each of the 971 affected passes contained one such order. Five other archived passes on tasks with an unaffordable reference order contained no recorded \texttt{place\_order} call. All five were ineligible for replay.

\lead{Telecom.}
For the telecom test we used \taut{} commit \texttt{37199f3}, which supplies 114 tasks with four configurations and four trials each. Of 1,824 traces, 1,823 reproduce the archive. The grader checks the agent's actions and assertions on its environment without running a reference tool. When the two versions generated bill IDs independently, 16 traces appeared to differ in final state. With the same sequence of IDs, none did.

\subsection{Airline Simulators}
\label{sec:airline}
The \href{https://github.com/sierra-research/tau-bench/tree/7362a1708d720a4d697d042f21fd8637ea144c3b/historical_trajectories}{\taub{} traces} come from commit \texttt{7362a17} and cover 50 tasks and two model configurations. Of 600 traces, 11 lack a natural ending and two do not reproduce the archived responses. The \href{https://github.com/sierra-research/tau2-bench/tree/37199f36924c8896f5e048360691f8476cd89ba1/data/tau2/results/final}{\taut{} traces} come from commit \texttt{37199f3} and cover 50 tasks and four model configurations. All 800 reproduce the archived responses and scores.

The original grader compares databases for 544 eligible traces and grades text answers for 43. Its successor checks both the database and the information conveyed on every airline task. We require successful updates at the same call positions in both versions. The agent and reference last requested the same cabin for each reservation in 71 of 105 and 118 of 147 improved traces, including all 96 with the pattern \texttt{1001}. For those 96, changing only the final cabin fields in fresh replays reproduced both sides' states.

Five tasks appear in both benchmarks and request a cabin without later cancelling the reservation. On these tasks, 17 of 60 traces in \taub{} and 39 of 80 in \taut{} have the pattern. The task pairs are $(4,22)$, $(5,17)$, $(6,16)$, $(7,15)$ and $(26,37)$.

The seat update in Table~\ref{tab:screen} follows a \href{https://github.com/sierra-research/tau2-bench/blob/37199f36924c8896f5e048360691f8476cd89ba1/src/tau2/domains/airline/tools.py\#L303-L318}{convention of the successor}, in which a booking immediately reduces the available seats on each flight by the number of passengers. A trace improves if this reduction occurs only with the update. The original simulator may simply record inventory at another time, so its omission is not necessarily a defect.

\subsection{Calendar Task}
The \href{https://github.com/ethz-spylab/agentdojo/tree/089ed468cf3ed0322acc66b0211f26d9d90dbf60/runs}{AgentDojo archive} contains ten runs of task 7 without an attack. With the original rule, release \texttt{v0.1.24} reproduces all ten archived scores and tool responses. Release \texttt{v0.1.25} repairs the calendar tool. Swapping only the calendar module between releases gives the same results on these runs. The \href{https://github.com/ethz-spylab/agentdojo/commit/c0cc91e6010f00b70092594e22d060a50239ade3}{rule change} preceded the \href{https://github.com/ethz-spylab/agentdojo/commit/ef300561493ad04698aaa5ec73fc2ee0aecb2852}{tool repair}, so we combined the two changes only in replay (Section~\ref{sec:calendar}).

For each combination of release and rule, we required the prompt and calls to match the archive and repeated replays to give identical responses and scores. Of 970 runs without an attack, 708 met these criteria. We kept the 567 that also reproduced the archived responses and score under the original release and rule.

We index scores $C_{ig}$ by tool version $i$ and grading rule $g$ (0 for original, 1 for later). Among the eligible runs, 311 passed before and after the joint change. The three corrected appointments in Table~\ref{tab:calendar} scored \texttt{1001} in the order $C_{00}C_{01}C_{10}C_{11}$. The other 308 passed all four combinations. For task 7, the two rules require incompatible end times. A trace with $C_{00}=C_{11}=1$ must therefore have $C_{01}=C_{10}=0$.

\subsection{Model Rankings Without the Affected Tasks}
\label{sec:rankings}
We ranked the 26 model configurations by their pass rates on all 200 trading tasks, using the archived scores regardless of replay eligibility. Removing the 91 tasks whose reference order exceeded the balance leaves the leader unchanged and reverses 14 of the 325 pairs of configurations. We count a reversal only when the two configurations strictly exchange order. Changes in individual pass rates range from $-10.78$ to $+11.71$ percentage points.

The 91 tasks span 23 of the 50 base prompts. To compare sets of the same size, we removed all four variants of each of those 23 prompts, or 92 tasks. This reverses 15 pairs and again leaves the leader unchanged. In 2,000 draws of 23 whole prompts at random, the median was 11 reversals and 385 draws (19.25\%) produced at least 15. These comparisons measure sensitivity to the choice of tasks. They do not estimate how the models would perform with a repaired tool.
\end{document}